\documentclass[aps,pra,reprint,amsmath,amssymb,nofootinbib,nobibnotes]{revtex4-2}
\usepackage[T1]{fontenc}
\usepackage{lmodern,microtype}
\usepackage[hidelinks]{hyperref}
\hypersetup{pdftitle={Approaching Tsirelson's Bound on Ising Half-Chains Near Criticality},
 pdfauthor={Itzhak Roditi}}
\newcommand{\Ts}{T_{\mathrm B}}
\newcommand{\Ss}{S_{\mathrm{sort}}}
\newcommand{\ds}{d_{\mathrm{sort}}}
\newcommand{\Tr}{\operatorname{Tr}}
\newcommand{\journalref}[2]{\href{https://doi.org/#1}{#2}}
\begin{document}
\title{Approaching Tsirelson's Bound on Ising Half-Chains Near Criticality}
\author{Itzhak Roditi}
\email{roditi@cbpf.br}
\thanks{ORCID iD \href{https://orcid.org/0000-0003-2363-5626}{0000-0003-2363-5626}}
\affiliation{CBPF -- Centro Brasileiro de Pesquisas Físicas,\\
Rua Dr. Xavier Sigaud 150, 22290-180, Rio de Janeiro, Brazil}
\begin{abstract}
At the critical field strength of the transverse-field quantum Ising chain, the ground-state supremum of the Clauser--Horne--Shimony--Holt (CHSH) expectation on complementary half-chains is known to equal Tsirelson's bound $2\sqrt2$. Our aim is to bound the number of spins next to the cut that each observer needs to control to resolve the difference between $2\sqrt2$ and the optimal half-chain expectation. Approaching criticality from the disordered side, we show that this deficit decreases as $x^{-1/24}$ up to logarithmic factors, where $x$ is the correlation length in lattice spacings. Pairing consecutive Schmidt weights realizes this deficit to within a constant factor. Blocks of $O(x\log x)$ spins per observer suffice to reproduce the optimal expectation within $x^{-b}$ for fixed $b>1/24$. Resolving the deficit to vanishing relative discrepancy already requires at least order $\sqrt{x}/(\log x)^{12}$ spins per observer. With blocks growing as $x^\beta$ for any $0<\beta<1/2$, the best expectation tends to Tsirelson's bound while its shortfall exceeds the half-chain deficit by a diverging factor.

\end{abstract}
\maketitle

\section{Introduction}
We consider the infinite, uniform quantum Ising chain in a transverse field, with formal Hamiltonian

\begin{equation}
 H=-\sum_{j\in\mathbb Z}\bigl(X_jX_{j+1}+hZ_j\bigr).
\end{equation}

The sum specifies the local interactions on the infinite lattice. Here $j$ labels a site and $X_j,Y_j,Z_j$ are the Pauli operators on that site. The exchange interaction favors alignment of neighboring spins along $X$, while the transverse field favors alignment along $Z$. The ferromagnetic exchange coupling is used as a unit of energy, so $h$ is the transverse field strength in these units. On the disordered side ($h>1$), the excitation gap is given by $2(h-1)$ and closes at the critical field strength $h=1$~\cite{pfeuty}.

A cut between sites 0 and 1 defines the two measurement regions. Alice controls the spins at sites $j\le0$ and Bob those at sites $j\ge1$.  At $h=1$, Keyl \emph{et al.}~\cite{keyl} showed that, in the critical ground state, suitable measurements on the two halves give a Clauser--Horne--Shimony--Holt (CHSH) expectation arbitrarily close to Tsirelson's bound $2\sqrt2$~\cite{chsh,tsir,note:keyl}.

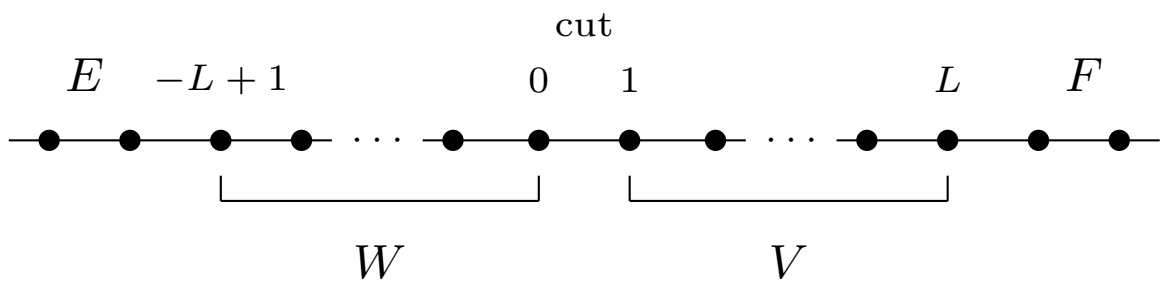
\begin{figure}[tbp]
\centering
\setlength{\unitlength}{.95pt}
\begin{picture}(234,65)
\put(2,31){\line(1,0){64}}
\put(84,31){\line(1,0){64}}
\put(166,31){\line(1,0){64}}
\multiput(10,31)(16,0){2}{\circle*{4}}
\multiput(44,31)(16,0){2}{\circle*{4}}
\multiput(71,31)(4,0){3}{\makebox(0,0){\scriptsize $\cdot$}}
\multiput(90,31)(17,0){2}{\circle*{4}}
\multiput(125,31)(17,0){2}{\circle*{4}}
\multiput(153,31)(4,0){3}{\makebox(0,0){\scriptsize $\cdot$}}
\multiput(172,31)(16,0){2}{\circle*{4}}
\multiput(206,31)(16,0){2}{\circle*{4}}
\put(44,19){\line(1,0){63}}\put(44,19){\line(0,1){5}}\put(107,19){\line(0,1){5}}
\put(125,19){\line(1,0){63}}\put(125,19){\line(0,1){5}}\put(188,19){\line(0,1){5}}
\put(75.5,7){\makebox(0,0){\small $W$}}\put(156.5,7){\makebox(0,0){\small $V$}}
\put(17,44){\makebox(0,0){\small $E$}}\put(215,44){\makebox(0,0){\small $F$}}
\put(44,43){\makebox(0,0){\scriptsize $-L+1$}}\put(107,43){\makebox(0,0){\scriptsize $0$}}
\put(125,43){\makebox(0,0){\scriptsize $1$}}\put(188,43){\makebox(0,0){\scriptsize $L$}}
\put(116,54){\makebox(0,0){\scriptsize cut}}
\end{picture}
\caption{\label{fig:cut}The cut between sites $0$ and $1$ divides the uniform Ising chain into two measurement regions. The brackets mark Alice's block $W$ (sites $-L+1$ through $0$) and Bob's block $V$ (sites $1$ through $L$). Each block contains $L$ consecutive spins. The ellipses indicate omitted interior sites. The rest of each observer's half-chain is labeled $E$ for Alice and $F$ for Bob.}
\end{figure}

At each field strength we keep the Ising chain in its ground state and vary the number $L$ of consecutive spins that each observer controls next to the cut (Fig.~\ref{fig:cut}). For $L=1$, Alice measures site $0$ and Bob measures site $1$. At and above the critical field strength, the largest CHSH expectation obtainable from these two spins equals the local bound of $2$~\cite{note:reflection}. With a larger block, each observer can choose a measurement that acts jointly on several spins on their own side of the cut. Keyl \emph{et al.} already asked how large the two regions must be to extract a Bell pair from a given state with prescribed fidelity [Ref.~\cite{keyl}, following Corollary~5.6]. Here the accuracy of the CHSH measurement must track the shrinking difference between the half-chain expectation and Tsirelson's bound.

Batle and Casas studied Bell correlations of two and three spins in the $XY$ chain~\cite{batle}, and Justino and de Oliveira examined CHSH correlations of spin pairs in the $XXZ$ chain~\cite{justino}. For the infinite Ising chain considered here, spin pairs at equal distances on opposite sides of a site have the same correlations by reflection symmetry. The monogamy of CHSH correlations then rules out a violation by either pair~\cite{oliveira,note:reflection}. The exact half-chain entanglement spectrum gives us a reference against which to assess what these block measurements can achieve.

We study the approach to Tsirelson's bound from the disordered side. For each $h>1$, the infinite chain has a unique pure ground state with bulk gap $2(h-1)$~\cite{pfeuty}. Since the interaction terms are uniformly bounded and couple only neighboring sites, Matsui's Corollary~1.6 gives the split property for the two half-chains~\cite{matsui}. In this pure ground-state representation, the Hilbert space therefore factors into left and right spaces. The von Neumann algebras generated by the spins on the two halves are \emph{type~I factors}, meaning here that each consists of all operators of the form $A\otimes I$ or $I\otimes B$, respectively, with $A$ and $B$ arbitrary bounded operators acting on the corresponding spaces and $I$ the identity on the other space. Tracing out the right half then gives the density matrix of the left half. The eigenvalues of this reduced density matrix are the Schmidt weights of the ground state. For the disordered Ising chain, they follow from the corner transfer matrix spectrum given by Peschel, Kaulke, and Legeza~\cite{peschel}, Eqs.~(8), (10), and (11). Following Liang and Doherty~\cite{liang}, we order the Schmidt vectors by decreasing weight, pair consecutive vectors, and use the optimal two-qubit CHSH settings within each pair. A pair with unequal weights falls short of $2\sqrt2$ even with these settings. We call the difference between $2\sqrt2$ and the expectation attained by this construction the \emph{sorted-pairing deficit}.

As the field strength approaches its critical value from above, the correlation length $\xi$ diverges. Write $x=\xi/a$ for this length in units of the lattice spacing $a$. We show that the sorted-pairing deficit decreases as $x^{-1/24}$ up to logarithmic factors. Optimizing over all half-chain settings can reduce this deficit by at most a field-independent factor, so the same exponent governs the optimized deficit. How much of either half must an observer control to resolve this shrinking deficit? Blocks of order $x\log x$ suffice. With $\lfloor x^\beta\rfloor$ spins per observer for any fixed $0<\beta<1/2$, the best expectation already tends to $2\sqrt2$, yet its shortfall divided by the optimized half-chain deficit diverges. Whether some block length growing more slowly than $x$ suffices remains open.

A similar geometry appears in relativistic quantum field theory. In one spatial dimension, the equal-time sections of two complementary wedges are half-lines that meet at a point. For the vacuum states they considered, Summers and Werner showed that the CHSH supremum for these wedges is $2\sqrt{2}$~\cite{swvac,swwedge}. For a massive free scalar field in $1+1$ dimensions, Carib\'e \emph{et al.}~\cite{caribewedge} used modular localization to study how the vacuum CHSH expectation depends on the choice of observables in the two wedges. For the massive Majorana field in the same geometry, Guimar\~aes \emph{et al.}~\cite{majoranawedge} showed that wedge observables can approach this supremum in the vacuum, although no choice of dichotomic observables attains it. Summers and Werner also established maximal violation for bounded regions that touch at a point (tangent double cones) in several classes of theories~\cite{swtangent}.

After defining the block measurements and the half-chain reference value in Sec.~\ref{sec:setup}, we use the Ising entanglement spectrum in Sec.~\ref{sec:deficit} to derive the near-critical scaling of the reference and optimized deficits. Sections~\ref{sec:sufficient} and~\ref{sec:necessary} then give sufficient and necessary block lengths for resolving the deficit. In Sec.~\ref{sec:resolve} we examine two neighboring spins and show how growing blocks can approach Tsirelson's bound while missing the half-chain deficit by a diverging factor. The discussion in Sec.~\ref{sec:discussion} returns to the question of whether blocks shorter than one correlation length can resolve the half-chain deficit. The appendices evaluate the two normalization products (Appendix~\ref{app:products}) and prove the correlation bound used in the recovery argument (Appendix~\ref{app:cluster}).

\section{CHSH measurement scheme and reference value}\label{sec:setup}
We evaluate expectations in the unique ground state on the disordered side. In our energy units, Pfeuty's dispersion relation~\cite{pfeuty,note:pfeuty} gives the bulk excitation gap
\begin{equation}
 g=2(h-1),\qquad h>1.
\end{equation}
Let $a$ be the lattice spacing and $\xi$ the exponential decay length of the order-parameter correlation. At fixed field strength $h>1$, Pfeuty's Eq.~(3.8) [Ref.~\cite{pfeuty}, p.~88], with $\lambda=1/h$, gives $\langle X_0X_r\rangle\sim C(h)r^{-1/2}h^{-r}$ for two spins separated by $r$ lattice spacings as $r\to\infty$, with $C(h)>0$. Hence $a/\xi=-\lim_{r\to\infty}r^{-1}\log|\langle X_0X_r\rangle|=\log h$. We write $x=\xi/a=1/\log h$ for the correlation length in lattice spacings. The near-critical limit $h\to1^{+}$ is thus equivalent to $x\to\infty$.

Alice's block $W$ consists of the $L$ consecutive spins immediately to the left of the cut, at sites $-L+1,\ldots,0$.  Bob's block $V$ consists of the $L$ spins immediately to the right, at sites $1,\ldots,L$. Each site carries one spin with Hilbert space $\mathbb C^2$. Taking the tensor product over the sites in each block gives
\begin{equation}
 \mathcal H_W=\bigotimes_{m=-L+1}^{0}\mathbb C^2,
 \qquad
 \mathcal H_V=\bigotimes_{m=1}^{L}\mathbb C^2.
\end{equation}

In each trial, Alice chooses one of two measurements on her block, labeled by the \emph{setting} $i\in\{0,1\}$. Her measurement can involve several spins jointly and returns a single sign $u=+1$ or $u=-1$. Independently of Alice's choice, Bob selects setting $j=0$ or $j=1$ and records a single sign $v=+1$ or $v=-1$. For each pair of settings $(i,j)$, the ground state can correlate the two recorded signs.

For each setting $i$, Alice's measurement is described by a two-outcome positive operator-valued measure (POVM)~\cite{nielsenchuang}. Its two elements, called \emph{effects}, are the positive operators $E^A_{+|i}$ and $E^A_{-|i}$ on $\mathcal H_W$. They sum to $I_W$, the identity on Alice's block. If the block has density matrix $\rho_W$, the probability of recording $u$ is $\Tr(\rho_W E^A_{u|i})$. Weighting the two probabilities by their recorded signs gives the mean $\Tr(\rho_W A_i)$, where $A_i=E^A_{+|i}-E^A_{-|i}$. Thus $A_i$ is self-adjoint with spectrum in $[-1,1]$ (a self-adjoint contraction). Conversely, any such $A_i$ defines a two-outcome POVM by $E^A_{u|i}=(I_W+uA_i)/2$. For Bob's setting $j$, the corresponding effects are $E^B_{v|j}=(I_V+vB_j)/2$, where $B_j$ is a self-adjoint contraction on $\mathcal H_V$ and $I_V$ is the identity on that space. For example, Alice could choose $A_0=Z_0$ to read the spin at site $0$, or use the collective observable $\prod_{m=-L+1}^{0} Z_m$ to record the product of all $L$ spin outcomes along $Z$.

Fix $h>1$ and a block length $L$. Write $\omega_h$ for the ground-state expectation on the infinite chain. The density matrix $\rho_{WV}$ on the two blocks reproduces this expectation for every operator $O$ supported on $W\cup V$ through $\Tr(\rho_{WV}O)=\omega_h(O)$. Thus enlarging the blocks preserves the expectation of every observable on the original sites. For settings $i,j$, the joint outcome probability is
\begin{equation}
 P(u,v\mid i,j)=\Tr\!\left[\rho_{WV}
   (E^A_{u|i}\otimes E^B_{v|j})\right].
\end{equation}
Averaging the product $uv$ therefore gives $\langle A_i\otimes B_j\rangle$, where the brackets denote expectation in $\rho_{WV}$. We include constant outcomes and retain every trial. The CHSH operator $\mathcal B$ and its expectation $S$ are
\begin{equation}
\begin{aligned}
 \mathcal B &= A_0\otimes(B_0+B_1)+A_1\otimes(B_0-B_1),\\
 S &= \Tr(\rho_{WV}\mathcal B).
\end{aligned}
 \label{bell}
\end{equation}
 We define $S_L^*(x)=\sup_{A_0,A_1,B_0,B_1}\Tr(\rho_{WV}\mathcal B)$, with $x=1/\log h$. The state $\rho_{WV}$ is fixed in this supremum. The two $A_i$ range over all self-adjoint contractions on $\mathcal H_W$, and the two $B_j$ over those on $\mathcal H_V$. The local bound is $2$, and Tsirelson's bound on the quantum expectation is $\Ts=2\sqrt2$~\cite{chsh,tsir}.

 To define the value that the finite blocks should reproduce, first give each observer access to an entire half-chain. For $h>1$, the split property discussed in the Introduction gives a tensor product of left and right Hilbert spaces~\cite{matsui}. In these spaces the pure ground-state vector $|\Omega\rangle$ has a Schmidt decomposition
\begin{equation}
 |\Omega\rangle=\sum_{n\ge1}\sqrt{p_n}\,|a_n\rangle\otimes|b_n\rangle .
\end{equation}
Here $|a_n\rangle$ and $|b_n\rangle$ are orthonormal Schmidt vectors on Alice's and Bob's halves, respectively. If both observers measure in their Schmidt bases, they obtain the same label $n$ with probability $p_n$. We order these probabilities as $p_1\ge p_2\ge\cdots$ and group the labels into pairs $(1,2),(3,4),\ldots$.

Each pair defines a two-dimensional subspace on each side. Within one pair, call the first and second Schmidt vectors on each half $|0\rangle$ and $|1\rangle$. For example, in the first pair $|00\rangle$ stands for $|a_1\rangle\otimes|b_1\rangle$. If the two weights are $p$ and $r$, the pair has total weight $p+r$, and the normalized component of the ground state in that pair is
\begin{equation}
 |\psi_{p,r}\rangle=\frac{\sqrt p\,|00\rangle+\sqrt r\,|11\rangle}{\sqrt{p+r}} .
\end{equation}
Within the pair, let $Z$ assign signs $+1$ and $-1$ to the two labels, and let $X$ exchange them. The labels on the two halves always agree, so $\langle Z\otimes Z\rangle_{p,r}=1$, where the subscript denotes expectation in $|\psi_{p,r}\rangle$. Acting with $X\otimes X$ exchanges $|00\rangle$ and $|11\rangle$. The overlap of the exchanged vector with the original one is therefore $c_{p,r}=\langle X\otimes X\rangle_{p,r}=2\sqrt{pr}/(p+r)$. For $p=r$, the normalized pair is a Bell state and both correlations equal one.

Alice chooses $Z$ or $X$. Bob's two settings are $Z\cos\theta+X\sin\theta$ and $Z\cos\theta-X\sin\theta$. The sum of Bob's settings selects the $Z\otimes Z$ correlation in Eq.~\eqref{bell}, and their difference selects $X\otimes X$. The CHSH expectation within the pair is thus $2(\cos\theta+c_{p,r}\sin\theta)$. Its maximum is $2\sqrt{1+c_{p,r}^2}$ at $\tan\theta=c_{p,r}$. Multiplying by the weight $p+r$ gives the pair's contribution to the full expectation,
\begin{equation}
 G(p,r)=2\sqrt{(p+r)^2+4pr}.
\end{equation}
Bob can use the maximizing angle for each pair and still have just two settings. Each setting is a single operator acting as the specified two-by-two matrix on each Schmidt-pair subspace. All four observables preserve the pair subspaces, so matrix elements between different pairs vanish. Summing over every pair gives the half-chain reference value $\Ss$ and its shortfall $\ds$ from Tsirelson's bound,
\begin{equation}
 \Ss=\sum_{i\ge1}G(p_{2i-1},p_{2i}),\qquad
 \ds=\Ts-\Ss .
 \label{target}
\end{equation}
The subscript $\mathrm{sort}$ refers to the chosen pairing. We consider two half-chain targets at the same field strength. One is the expectation $\Ss$ of these settings. The other is the supremum $S_\infty^*$ over all half-chain settings in the same ground state. Their deficits from $\Ts$ are $\ds$ and $d_{\rm opt}=\Ts-S_\infty^*$, respectively. For either target, resolving its deficit means that Alice and Bob can choose measurements on their blocks whose expectation $S$ differs from the target by an amount negligible compared with its deficit. The corresponding conditions as $h\to1^+$ are $|S-\Ss|/\ds\to0$ for the sorted pairing and $(S_\infty^*-S)/d_{\rm opt}\to0$ for the supremum.

\section{Deficit and block length}\label{sec:deficit}
Let $p_1$ denote the largest Schmidt weight, the probability of the most likely outcome when either observer measures in the Schmidt basis. As the field strength approaches its critical value from above, the largest weight decays as $p_1\sim(8x)^{-1/24}$~\cite{peschelzhao} [Eq.~\eqref{p1asym}], and the same power of $x$ governs the half-chain deficit $\ds$ up to logarithmic factors. For sufficiently large $x$, we find
\begin{equation}
 c\,\frac{x^{-1/24}}{(\log x)^{3/2}}\le\ds(x)\le  C\,\frac{x^{-1/24}}{\log x}
 \label{deficit}
\end{equation}
where $c$ and $C$ are positive constants independent of the field strength. In particular, $\log\ds/\log x\to-1/24$.  These bounds follow from an exact factorization of the deficit, Eq.~\eqref{exact} below, which holds for every $h>1$.

Allowing each observer to choose any two self-adjoint contractions on the full half-chain gives the optimized deficit $d_{\rm opt}$. For each $h>1$ we find
\begin{equation}
 (1-1/\sqrt2)\,\ds\ \le\ d_{\rm opt}\ \le\ \ds .
 \label{optcomp}
\end{equation}
Thus Eq.~\eqref{deficit} also bounds $d_{\rm opt}$, with a change of the lower constant. In particular $\log d_{\rm opt}/\log x\to-1/24$. This comparison fixes the exponent while allowing $S_\infty^*-\Ss$ to be of the same order as $\ds$. We therefore specify which half-chain expectation a block is to reproduce.

For fixed $b>1/24$, let $L_{\rm req}(x,b)$ be the least number of spins per observer for which settings exist with $|S-\Ss|\le x^{-b}$. For all sufficiently large $x$, our bounds on this length are
\begin{equation}
 c_b\,\frac{\sqrt{x}}{(\log x)^{12}}\le L_{\rm req}(x,b)
 \le \lceil C_b x\log x\rceil
 \label{window}
\end{equation}
with positive constants $c_b,C_b$ independent of $x$. The same length bounds hold if the target is $S_\infty^*$, as shown in Secs.~\ref{sec:sufficient} and \ref{sec:necessary}. Since $L$ counts spins, we write $\lceil y\rceil$ for the smallest integer greater than or equal to $y$.

The block deficit $\Ts-S$ and the half-chain deficit $\ds=\Ts-\Ss$ differ by $|S-\Ss|$ in absolute value. For settings within the prescribed tolerance, Eq.~\eqref{deficit} bounds this difference as a fraction of the half-chain deficit,
\begin{equation}
 \frac{|S-\Ss|}{\ds}
 \le c^{-1}x^{-(b-1/24)}(\log x)^{3/2}\longrightarrow0 .
\end{equation}
By Eq.~\eqref{optcomp}, the same absolute tolerance also gives vanishing relative discrepancy when the target is $S_\infty^*$. Relative resolution alone allows a more slowly decreasing discrepancy, for example the target deficit divided by $\log x$. At $b=1/24$, Eq.~\eqref{deficit} gives $x^{-1/24}/\ds\ge(\log x)/C$, so the tolerance itself eventually exceeds the deficit by an arbitrarily large factor.

The length $L_{\rm req}(x,b)$ can equivalently be read off from the best block expectation $S_L^*$. The allowed observables on finite blocks form a compact set and $S$ is continuous, so some settings attain $S_L^*$. If $\Ss-x^{-b}\le S_L^*\le\Ss$, these settings already achieve the prescribed tolerance. If $S_L^*>\Ss$, multiplying both of Alice's observables by $\Ss/S_L^*$ preserves the contraction bound and gives $S=\Ss$ by linearity. Thus the least qualifying length is the first $L$ for which $S_L^*\ge\Ss-x^{-b}$.

\subsection{From the entanglement spectrum to the Bell deficit}
A pair of total weight $w=p+r$ would contribute $w\Ts$ at the quantum maximum. The pair achieves $G(p,r)$, leaving a deficit $D(p,r)=w\Ts-G(p,r)$. With $w>0$, rationalizing the difference gives
\begin{equation}
 D(p,r)=w\Ts-G(p,r)=
 \frac{2(p-r)^2}{\sqrt2\,w+\sqrt{w^2+4pr}} .
 \label{pairdeficit}
\end{equation}
A pair of equal probabilities has zero deficit. An unmatched label, represented by $r=0$, contributes $p(\Ts-2)$. Between these limits the denominator is at least $(\sqrt2+1)(p-r)$ for $p\ge r$, so $D(p,r)\le(\Ts-2)(p-r)$. Every deficit is nonnegative, and the sum of the first $m$ paired differences obeys
\begin{equation}
 \sum_{i=1}^m(p_{2i-1}-p_{2i})
 =p_1-p_{2m}-\sum_{i=1}^{m-1}(p_{2i}-p_{2i+1})\le p_1 .
\end{equation}
The total deficit $\ds$ lies between the loss from the first pair and the upper bound set by the largest Schmidt weight,
\begin{equation}
 D(p_1,p_2)\le\ds=\sum_iD(p_{2i-1},p_{2i})
                  \le(\Ts-2)p_1 .
 \label{specbound}
\end{equation}
 These bounds hold for any Schmidt spectrum. For the Ising chain they can be replaced by an exact expression.

The exact half-chain spectrum [Eqs.~(10)--(14) of Ref.~\cite{peschel}] gives the half-chain entanglement energies $(2j+1)s$, $j=0,1,\ldots$, with independent occupations $n_j=0,1$. Let $\boldsymbol n=(n_0,n_1,\ldots)$ denote the list of occupations. We measure entanglement energies relative to the empty configuration, so a configuration of probability $p(\boldsymbol n)$ has entanglement energy $\mathcal E(\boldsymbol n)=-\log[p(\boldsymbol n)/p_1]$, where $p_1$ is the probability of the empty configuration. In these units $\mathcal E(\boldsymbol n)=\sum_j n_j(2j+1)s$ is dimensionless and describes the reduced state. The spacing parameter is $s=\pi K(k')/K(k)$, where $k=h^{-1}$, $k'=\sqrt{1-k^2}$, and $K(k)=\int_0^{\pi/2}(1-k^2\sin^2\theta)^{-1/2}d\theta$.  We put $z=e^{-s}$, the ratio of configuration probabilities whose total entanglement energies differ by $s$. Define the normalization product
\begin{equation}
 Z(t)=\prod_{j\ge0}(1+e^{-t(2j+1)s}),\qquad t>0.
\end{equation}
The empty configuration has probability $p_1=1/Z(1)$. Occupying only mode zero gives $p_2=p_1e^{-s}$. Taking the square root of a configuration probability halves its exponent and replaces the normalization $Z(1)$ by $\sqrt{Z(1)}$. Summing over occupations therefore gives $M=\sum_i\sqrt{p_i}=Z(1/2)/\sqrt{Z(1)}$. We use $M$ to bound the total probability of the Schmidt labels discarded in the recovery proof.

The largest weight $p_1$ sets the scale of the deficit, and $M$ controls the effect of the small weights in the recovery estimate. Appendix~\ref{app:products} evaluates the two products and gives
\begin{equation}
 p_1=2^{-1/6}e^{s/24}(kk')^{1/12},\label{p1closed}
\end{equation}
\begin{equation}
 M=(1+k)^{3/16}(1-k)^{-1/16}.\label{Mclosed}
\end{equation}
Exponentiating the negative of Peschel and Zhao's expression for $-\log p_1$ in the disordered half-chain [Eq.~(15) of Ref.~\cite{peschelzhao}] gives Eq.~\eqref{p1closed}. Appendix~\ref{app:products} derives the same identity from the normalization product.
To find how $p_1$ varies with the correlation length, recall that $k=e^{-1/x}$. As $x\to\infty$, $k$ tends to one and the complementary modulus obeys
\begin{equation}
 k'=\sqrt{1-e^{-2/x}}\sim\sqrt{2/x}.
\end{equation}
Here $\sim$ means that the ratio tends to one. Since $K(k')\to\pi/2$ and $K(k)=\log(4/k')+o(1)$~\cite{dlmf}, the spacing satisfies
\begin{equation}
 s\sim\frac{\pi^2}{\log(8x)}. \label{sasym}
\end{equation}
The small-$s$ expansions thus concern the regime $\log(8x)\gg\pi^2$. In Eq.~\eqref{p1closed}, both $k^{1/12}$ and $e^{s/24}$ tend to one. The power of $x$ comes entirely from raising $k'$ to the power $1/12$, which gives
\begin{equation}
 p_1\sim 2^{-1/6}\left(\frac{2}{x}\right)^{1/24}
       =(8x)^{-1/24}.\label{p1asym}
\end{equation}
The first Schmidt pair contributes a deficit of order $p_1s^2$, while the total deficit from all pairs is bounded above by a constant times $p_1$. Since $s$ decreases only logarithmically with $x$, these bounds already establish the exponent $-1/24$ for the sorted-pairing deficit. The calculation in Sec.~\ref{sec:paircount} sharpens the logarithmic factors in both bounds.

The exponent $1/24$ has an interpretation in conformal field theory. The R\'enyi entropy of order infinity (the min-entropy) of the half-chain is $-\log p_1$, with a natural logarithm. In the operational definition of Eisert and Cramer~\cite{eisertcramer}, the largest maximally entangled state obtainable with certainty from a single copy has Schmidt rank $\lfloor1/p_1\rfloor$. The logarithm of this rank agrees with $-\log p_1$ to leading order as $p_1\to0$. For an interval of $L$ sites in an infinite critical chain with central charge $\mathsf c$, the coefficient of $\log L$ in the interval min-entropy is $\mathsf c/6$~\cite{peschelzhao,orus}. Our geometry has a single cut in an infinite chain on the gapped side. For fixed integer $n>1$, the single-cut scaling of the R\'enyi moments [Eq.~(63) of Ref.~\cite{calabresecardy}] gives $-\log\Tr\rho_A^n=(\mathsf c/12)(n-1/n)\log x+O_n(1)$, where $\rho_A$ is the left half-chain density matrix. Its eigenvalues sum to one, so $p_1^n\le\Tr\rho_A^n\le p_1^{n-1}$. Taking logarithms and then $x\to\infty$ bounds the lower and upper limiting values of $(-\log p_1)/\log x$ by $(\mathsf c/12)(1-1/n^2)$ from below and $(\mathsf c/12)(1+1/n)$ from above. Both bounds tend to $\mathsf c/12$ as $n\to\infty$. The Ising value $\mathsf c=1/2$ thus accounts for the exponent in Eq.~\eqref{p1asym}.

For the recovery estimate, substituting $1-k\sim1/x$ and $1+k\to2$ into Eq.~\eqref{Mclosed} gives
\begin{equation}
 M\sim(8x)^{1/16}.\label{asymp}
\end{equation}

\subsection{Exact factorization of the sorted-pairing deficit}\label{sec:paircount}
A configuration $\{n_j\}$ has weight $p_1z^m$, where the integer $m=\sum_jn_j(2j+1)$ is its level. Let $\gamma_m$ be the number of configurations at level $m$, that is, the number of partitions of $m$ into distinct odd parts, and let $N_m=\sum_{n\le m}\gamma_n$ count the Schmidt states up to level $m$. One has $\gamma_0=\gamma_1=1$ and $\gamma_2=0$. For $m\ge3$ one has $\gamma_m\ge1$, since $m$ itself is an admissible partition when $m$ is odd and $\{1,m-1\}$ is one when $m$ is even.

In the ordered list, the states of one level are adjacent and have equal weights, so a pair formed within a level has zero deficit. For an occupied level $m$, a pair crosses its upper boundary precisely when the last state of that level occupies an odd position, that is, when $N_m$ is odd. Its partner is then the first state of the next occupied level. For example, the ordered list begins with levels $0,1,3,4$, each occurring once. The first two pairs therefore cross from $0$ to $1$ and from $3$ to $4$. Because $N_1=N_2=2$ is even, a crossing occurs only for $m=0$ or $m\ge3$, and in both cases the next occupied level is $m+1$. Such a pair has weights $p_1z^m$ and $p_1z^{m+1}$. Since $D$ is homogeneous of degree one, its deficit is $p_1z^mD(1,z)$. Summing over levels gives
\begin{equation}
 \ds=D(p_1,p_2)\,\Theta(z),\qquad
 \Theta(z)=\sum_{\substack{m\ge0\\ N_m\ \mathrm{odd}}}z^m ,
 \label{exact}
\end{equation}
where $D(p_1,p_2)=p_1D(1,z)$ is the first pair's deficit because $p_2=p_1z$. Equation~\eqref{pairdeficit} gives
\begin{equation}
 D(1,z)=\frac{2(1-z)^2}{\sqrt2\,(1+z)+\sqrt{1+6z+z^2}} .
\end{equation}
The series begins $\Theta(z)=1+z^3+z^5+z^7+z^8+\cdots$. Since $N_0=1$ is odd while $N_1$ and $N_2$ are even,
\begin{equation}
 1\le\Theta(z)\le1+\frac{z^3}{1-z} .
 \label{thetabound}
\end{equation}

For $z\to0$, Eq.~\eqref{thetabound} gives $\ds=p_1D(1,z)[1+O(z^3)]$. Near criticality $s\to0$. Since $1-e^{-s}\sim s$ and the denominator of $D(1,e^{-s})$ tends to $4\sqrt2$, we have $D(1,e^{-s})\sim s^2/(2\sqrt2)$. The upper estimate in Eq.~\eqref{thetabound} gives $\ds\le C_1 p_1s$ for a constant $C_1$ independent of the field strength. The first pair alone accounts for a loss of order $p_1s^2$. To strengthen the lower bound, we count further pairs with unequal weights.

Write $a_m=0$ for even $N_m$ and $a_m=1$ for odd $N_m$. We first work with the formal power series $\Theta(t)=\sum_{m\ge0}a_mt^m$, so that reduction modulo two acts on the integer coefficients. We evaluate the series at real $0<t<1$ after returning to nonnegative integer coefficients. Define Euler's product $\phi(t)=\prod_{j\ge1}(1-t^j)$. Choosing each odd part at most once gives $\sum_m\gamma_m t^m=\prod_{j\ge1,\ j\ {\rm odd}}(1+t^j)$. To retain only the parity of these counts, reduce the coefficients modulo two. In this arithmetic $1+t^j\equiv1-t^j$ and $(1-t^j)^2\equiv1-t^{2j}$. Removing the even factors from Euler's product gives
\begin{equation}
\begin{aligned}
 \prod_{j\ {\rm odd},\,j>0}(1+t^j)
 &\equiv \prod_{j\ {\rm odd},\,j>0}(1-t^j)
 =\frac{\phi(t)}{\phi(t^2)}\\
 &\equiv\frac{\phi(t)}{\phi(t)^2}=\frac{1}{\phi(t)}
 \pmod 2 .
\end{aligned}
\end{equation}
Division by $1-t$ sums the coefficients through each level $m$, giving $N_m$. Since $a_m\equiv N_m\pmod2$, the resulting series agrees coefficient by coefficient with $\Theta(t)$ modulo two. Multiplying through by $\phi(t)$ yields
\begin{equation}
 \phi(t)\Theta(t)\equiv(1-t)^{-1}\pmod2 .
\end{equation}
Let $g_j=j(3j-1)/2$ for each integer $j$. Euler's pentagonal identity gives $\phi(t)=\sum_{j\in\mathbb Z}(-1)^jt^{g_j}$~\cite{dlmf}. Dropping the signs preserves parity. In the product $\Theta(t)\sum_j t^{g_j}$, now formed over the integers, each coefficient is nonnegative and odd, hence at least one. Both series converge for $0<t<1$. At such $t$ the coefficient inequality gives
\begin{equation}
 \Theta(t)\sum_j t^{g_j}\ge (1-t)^{-1}.
\end{equation}
Set $t=e^{-s}$. Since $g_j\ge j^2$, comparison with a Gaussian integral bounds the sum by $1+2\int_0^\infty e^{-sy^2}dy=1+\sqrt{\pi/s}$. Hence
\begin{equation}
 \Theta(e^{-s})\ge[(1-e^{-s})(1+\sqrt{\pi/s})]^{-1}.
\end{equation}
Multiplying by $p_1 D(1,e^{-s})$ bounds $\ds$ below by a positive constant times $p_1s^{3/2}$. Together with the upper bound $C_1p_1s$, Eqs.~\eqref{sasym} and \eqref{p1asym} give Eq.~\eqref{deficit}. Taking logarithms and dividing by $\log x$ gives the exponent $-1/24$ since $\log\log x/\log x\to0$.

The two estimates still differ by a factor proportional to $\sqrt{\log x}$. Since $D(1,e^{-s})\sim s^2/(2\sqrt2)$ and $1-e^{-s}\sim s$, a matching lower bound of order $p_1s$ is equivalent to showing that the weighted fraction $(1-e^{-s})\Theta(e^{-s})$ of levels with odd $N_m$ stays bounded away from zero as $s\to0$. The congruence identifies where the parity changes. Indeed, $1/\phi(t)=\sum_{m\ge0}\mathfrak{p}(m)t^m$, where $\mathfrak{p}(m)$ counts the unrestricted partitions of $m$~\cite{dlmf}. Thus $(1-t)\Theta(t)\equiv1/\phi(t)\pmod2$, so $a_m$ differs from $a_{m-1}$ precisely when $\mathfrak{p}(m)$ is odd, with $a_{-1}=0$. Estimating the weighted fraction also requires control of how long $a_m$ stays equal to one between changes.

\subsection{Optimization over the two half-chains}
To prove Eq.~\eqref{optcomp}, consider two independent local channels, each taking its half to one output qubit. Let $F$ be the supremum of the expectation of the Bell projector $|\Phi\rangle\langle\Phi|$ in the output, with $|\Phi\rangle=(|00\rangle+|11\rangle)/\sqrt2$. Each channel is completely positive and trace preserving. For a pure input with decreasing Schmidt weights $p_k$, Eq.~(14) and Appendix B of Bardyn \emph{et al.}~\cite{bardyn} give
\begin{equation}
 1-F=\tfrac12\sum_{j\ge1}
       \big(\sqrt{p_{2j-1}}-\sqrt{p_{2j}}\big)^2 .
 \label{infidelity}
\end{equation}
Within a pair of weights $p,r$, setting Bob's angle to $\pi/4$ gives the weighted contribution $\sqrt2(\sqrt p+\sqrt r)^2$. These contributions sum to $\Ts F$ by Eq.~\eqref{infidelity} and normalization of the weights. Choosing the best angle in each pair can only increase this value, so $\Ss\ge\Ts F$. Conversely, every achievable CHSH expectation $S$ satisfies $F\ge(S-2)/(\Ts-2)$ by Eq.~(19) of Ref.~\cite{bardyn}. Taking the supremum and combining the two inequalities yields
\begin{equation}
 \frac{\ds}{\Ts}\le 1-F\le\frac{d_{\rm opt}}{\Ts-2}.
 \label{fcompare}
\end{equation}
The sorted settings themselves attain $\Ss$, which proves the other side of Eq.~\eqref{optcomp}. The comparison requires no assumption that consecutive pairing maximizes CHSH. Kaniewski's extraction bound~\cite{kaniewski} improves the lower coefficient in Eq.~\eqref{optcomp} to $4/(5+2\sqrt2)$.

For completeness, truncate the Schmidt expansion to its first $2m$ terms and normalize. The resulting pure states converge in trace norm. Every CHSH operator has norm at most $\Ts$, and every Bell projector pulled back through the channels has norm at most one, so convergence of both optimizations is uniform in the choices made. On a truncated state one may compress the settings to its support and extend any support settings by zero. One may likewise restrict a channel to the support or extend it by preparing a fixed qubit state on the orthogonal complement. This gives the finite-dimensional optimizations on every truncation. Self-adjoint contractions are allowed because each is an average of reflections by spectral calculus, and the CHSH expression is linear in each setting. Passing to the limit proves Eqs.~\eqref{infidelity} and \eqref{fcompare} for the split half-chains.

\section{A sufficient block length}\label{sec:sufficient}
\subsection{Decoupling the exterior from the opposite half}
In Fig.~\ref{fig:cut}, write $A=EW$ and $B=VF$ for the full halves. Inside each full half the spin operators on the finite block act on a tensor factor. The exterior spins commute with them and together they generate the full half-chain algebra, giving the decomposition into $E,W,V,F$.  Suppose first that Alice discards $E$ while Bob keeps all of $B$. Since the ground state on $EWVF$ is pure, $W$ purifies the joint state of $E$ and $B$; if that state is close to a product, a map acting on $W$ alone can approximately recover the joint state of the two halves. We therefore bound the correlations of $E$ with the whole opposite half.

At fixed $h$, abbreviate $\omega_h$ to $\omega$. For contractions $O_E$ on $E$ and $O_B$ on $B$, consider the connected correlation $\omega(O_E O_B)-\omega(O_E)\omega(O_B)$. Let $\kappa(L)$ be the supremum of its absolute value over such pairs and over the corresponding pairs on $A,F$. The supports can extend arbitrarily far from the cut. We need a bound whose prefactor is independent of their sizes.

Appendix~\ref{app:cluster} combines the Lieb--Robinson bound~\cite{liebrobinson,lr} with the Gaussian frequency filter of Nachtergaele and Sims~\cite{ns} to obtain
\begin{equation}
 \kappa(L)\le C_0 e^{-L/\ell},\qquad
 \ell=\max\{2/\mu,4v/(\mu g)\},\quad L\ge\ell .
 \label{cluster}
\end{equation}
Here $\mu>0$ is a fixed spatial decay rate in lattice units, $v>0$ is the time growth rate in the commutator bound, and $g=2(h-1)$ is the bulk excitation gap. Both $v$ and the prefactor $C_0$ can be chosen uniformly near criticality. Since $h=e^{1/x}$, the length $\ell$ is $O(x)$.

\subsection{From correlation estimates to a recovery map}
 Equation~\eqref{cluster} bounds correlations of product observables, whereas recovery requires a bound in trace norm. With subscripts denoting marginals of the ground state $\rho$, let
\begin{equation}
 H_E=\rho_{EB}-\rho_E\otimes\rho_B,\qquad
 d_E=\|H_E\|_1,
\end{equation}
where $\|H\|_1=\Tr\sqrt{H^\dagger H}$ is the trace norm. By translation invariance, $\rho_E$ has the same eigenvalues $p_i$ as the central half-chain state. Project $E$ onto its $R$ most probable eigenvectors with projector $P$, extended by identity on $B$. The discarded weight $t_R$ obeys
\begin{equation}
 t_R=\sum_{i>R}p_i\le\sqrt{p_{R+1}}M\le M^2/R .
\end{equation}
The last bound follows from $R\sqrt{p_{R+1}}\le\sum_{i\le R}\sqrt{p_i}$.

For $i,j\le R$, the matrix element $\langle i|H_E|j\rangle$ is an operator on $B$. For any contraction $Y$ on $B$, put $X_{ji}=|j\rangle\langle i|$ on $E$. By the definition of the partial trace,
\begin{equation}
 \Tr_B\!\left[\langle i|H_E|j\rangle Y\right]
 =\omega(X_{ji}Y)-\omega(X_{ji})\omega(Y).
\end{equation}
The right-hand side has absolute value at most $\kappa(L)$. Taking the supremum over $Y$ gives the trace norm of the matrix element, so summing the $R^2$ terms bounds $\|PH_EP\|_1$ by $R^2\kappa(L)$. For each of the two states $\sigma=\rho_{EB}$ and $\sigma=\rho_E\otimes\rho_B$, the remainder $\sigma-P\sigma P=(I-P)\sigma+P\sigma(I-P)$ has trace norm at most $2\sqrt{t_R}$, by factoring $\sigma=\sqrt{\sigma}\sqrt{\sigma}$ and applying Hilbert--Schmidt Cauchy--Schwarz. Adding the two remainder bounds to the contribution from the $R^2$ retained matrix elements gives
\begin{equation}
\begin{aligned}
 d_E &\le R^2\kappa(L)+4M/\sqrt R \\
     &\le 8M^{4/5}\kappa(L)^{1/5}.
\end{aligned}
\end{equation}
For the second line take $R=\lceil(M/\kappa(L))^{2/5}\rceil$ with $0<\kappa(L)\le1$. At zero correlation the states already factorize. Reflection gives the same estimate for $d_F=\|\rho_{AF}-\rho_A\otimes\rho_F\|_1$.

We now use the bound on $d_E$ to construct a recovery map acting on $W$ alone. The construction compares purifications of $\rho_{EB}$ and $\rho_E\otimes\rho_B$. Introduce a copy $\widehat A$ of Alice's full half and an auxiliary system $E'$ purifying $\rho_E$. The vector
\begin{equation}
 |\phi\rangle_{EE'}\otimes|\Omega\rangle_{\widehat A B}
\end{equation}
purifies $\rho_E\otimes\rho_B$, where $\Omega$ is a copy of the ground vector. The physical ground state purifies $\rho_{EB}$ using $W$. Uhlmann's theorem~\cite{uhl} supplies an isometry $J_A:W\to E'\widehat A$ aligning these purifications with overlap equal to the root fidelity $f=\|\sqrt{\rho_{EB}}\sqrt{\rho_E\otimes\rho_B}\|_1$. The auxiliary space may be enlarged to extend the aligning map to an isometry on all of $W$. The trace-distance inequality~\cite{fvdg} gives $1-f\le d_E/2$, so the trace norm between the two pure-state projectors is $2\sqrt{1-f^2}\le2\sqrt{d_E}$. Tracing out the auxiliary systems yields a recovery channel
\begin{equation}
 \mathcal R_A(\sigma)=\Tr_{E'}(J_A\sigma J_A^\dagger)
\end{equation}
on $W$. The trace norm of the difference between the recovered state on $\widehat A B$ and the target ground state is at most $2\sqrt{d_E}$.

Construct $\mathcal R_B$ on $V$ by reflection and identify each copy of a recovered half with the original Hilbert space. First trace out $F$ in Alice's one-sided estimate. Contractivity of the trace norm gives
\begin{equation}
 \|(\mathcal R_A\otimes\mathrm{id}_V)(\rho_{WV})-\rho_{AV}\|_1
 \le 2\sqrt{d_E},
\end{equation}
where $\mathrm{id}_V$ is the identity channel on $V$.  Applying $\mathrm{id}_A\otimes\mathcal R_B$ to both states can only decrease their distance. Bob's one-sided estimate puts $(\mathrm{id}_A\otimes\mathcal R_B)(\rho_{AV})$ within $2\sqrt{d_F}$ of $\rho_{AB}$. The triangle inequality then gives $\|(\mathcal R_A\otimes\mathcal R_B)(\rho_{WV})-\rho_{AB}\|_1\le2(\sqrt{d_E}+\sqrt{d_F})$. An observer can obtain the recovered expectation of a half-chain observable $A_i$ by directly measuring
\begin{equation}
 A_i^{(L)}=J_A^\dagger(I_{E'}\otimes A_i)J_A
\end{equation}
on Alice's block $W$, and similarly for $B_j$ on Bob's block $V$. This compression preserves self-adjointness and norm at most one. Taking the four observables in Eq.~\eqref{target} and using the CHSH operator norm bound $\Ts$ gives
\begin{equation}
\begin{aligned}
 |S^{(L)}-\Ss|&\le2\Ts(\sqrt{d_E}+\sqrt{d_F})\\
              &\le4\Ts\sqrt8\, M^{2/5}\kappa(L)^{1/10}.
\end{aligned}
 \label{pullback}
\end{equation}
 The derivation of Eq.~\eqref{pullback} uses only the purity of the ground state, the factorization of the Hilbert space, the finiteness of $M$ for the exterior half-chains, and the correlation bound $\kappa(L)$. It applies to any four self-adjoint half-chain contractions under these hypotheses. For unequal exterior spectra, use the larger of the two sums of square roots of eigenvalues as $M$.

\subsection{The length needed at a given precision}
Put $C_{\rm rec}=4\Ts\sqrt8\,C_0^{1/10}$. Combining Eqs.~\eqref{cluster} and \eqref{pullback}, a sufficient integer length for $|S^{(L)}-\Ss|\le\delta$, with tolerance $\delta>0$, is
\begin{equation}
\begin{aligned}
 L=\Big\lceil\max\big\{&\ell,\ \ell\log C_0,\\
                       &10\ell\log(C_{\rm rec}M^{2/5}/\delta)\big\}\Big\rceil .
\end{aligned}
\end{equation}
The first two entries ensure that $L\ge\ell$ and $C_0e^{-L/\ell}\le1$, as required for the clustering and truncation estimates. For $\delta=x^{-b}$, the last logarithm is $(b+1/40)\log x+O(1)$ because  $M^{2/5}\sim(8x)^{1/40}$ by Eq.~\eqref{asymp}. This proves the sufficient length in Eq.~\eqref{window}.

For a given ground state and block length, the recovery channels can be chosen independently of the measurement settings. The bound in Eq.~\eqref{pullback} therefore holds uniformly for every choice of the four settings. Given $\delta=x^{-b}$, choose half-chain settings within $\delta/2$ of $S_\infty^*$ and choose the length for a recovery accuracy of $\delta/2$. This changes the logarithm in the length estimate by an additive $\log 2$. Hence $O_b(x\log x)$ spins per observer suffice to reproduce $S_\infty^*$ within $x^{-b}$ as well.

\section{A necessary block length}\label{sec:necessary}
\subsection{What the two largest interval weights imply}
Give Bob access to the entire complement of Alice's $L$-site block $W$. Enlarging his region can only increase the supremum. Across this bipartition the ground state is pure, and its Schmidt weights are the eigenvalues of $\rho_W$, Alice's reduced density matrix. Indeed the block algebra is a full matrix algebra, so in the pure ground-state representation the Hilbert space factors across $W$ and its complement. We may even grant Bob every bounded operator on the complementary factor. Write $P_L$ and $P'_L$ for the largest and second largest eigenvalues, counted with multiplicity. Applying the upper bound on $1-F$ in Eq.~\eqref{fcompare} to this enlarged problem and keeping just the first term in Eq.~\eqref{infidelity} gives
\begin{equation}
 \Ts-S_L^*\ge\tfrac12(\Ts-2)(\sqrt{P_L}-\sqrt{P'_L})^2 .
 \label{firstblock}
\end{equation}
It therefore suffices to estimate two eigenvalues of one observer's block.

 Translate an interval of $n$ spins to sites $1,\ldots,n$. On consecutive sites the Jordan--Wigner transformation defines Majorana operators $a_j=(\prod_{m=1}^{j-1}Z_m)X_j$ and $b_j=(\prod_{m=1}^{j-1}Z_m)Y_j$, using a common left endpoint for the strings. Even products are independent of the choice of endpoint to their left. In the parity-invariant Ising ground state the odd products vanish. The nontrivial cross-correlations are $g_r=\langle-i a_{j+r}b_j\rangle$, with Fourier representation~\cite{pfeuty,peschel}
\begin{equation}
 g_r=\int_0^{2\pi} e^{-irk} f_h(k)\frac{dk}{2\pi},\qquad
 f_h(k)=\frac{h-e^{ik}}{|h-e^{ik}|}.
 \label{symbol}
\end{equation}
Wick factorization determines all higher even moments. On a consecutive spin interval these moments, together with the vanishing of the odd ones, determine the whole density matrix.

Let $Q_h$ denote the operator with matrix entries $g_{i-j}$ on square-summable sequences of lattice sites. Fourier transformation turns it into multiplication by $f_h$ and hence it is unitary. If $P$ projects onto the interval, its compression $Q_n=PQ_hP$ on that interval has singular values $0\le\nu_j\le1$. Real orthogonal changes of the two Majorana bases diagonalize the cross-correlations. Call the new Majorana operators $\tilde a_j,\tilde b_j$ and put $\tau_j=-i\tilde a_j\tilde b_j$. These commuting sign observables have means $\nu_j$. The interval density matrix is
\begin{equation}
 \rho_n=2^{-n}\prod_{j=1}^n(I+\nu_j\tau_j).
\end{equation}
In the transformed basis the only two-point expectations between distinct Majoranas are those within the matched pairs. To verify the identity, compare Majorana moments. For a monomial in distinct Majoranas, Wick's rule makes the expectation vanish unless each participating mode occurs as a complete pair. For a product of distinct $\tau_j$ the expectation is the product of the corresponding $\nu_j$. The displayed density matrix gives these same moments, which fix the operator because the monomials span all interval spin matrices~\cite{cov}. Each joint sign pattern has a rank-one projector. Indeed, the projector $2^{-n}\prod_j(I\pm \tau_j)$ has trace one since every nonidentity monomial is traceless.

Take $n=L$ and write $\nu=\min_j\nu_j$. The all-plus sign pattern gives the largest weight. Flipping a single sign multiplies that weight by $(1-\nu_j)/(1+\nu_j)$, whose largest value occurs at $\nu_j=\nu$. Further flips can only decrease the product. Hence
\begin{equation}
 P_L=\prod_{j=1}^{L}\frac{1+\nu_j}{2},\qquad
 \frac{P'_L}{P_L}=\frac{1-\nu}{1+\nu}.
 \label{leadingblock}
\end{equation}
Since $\sqrt{(1-\nu)/(1+\nu)}=\sqrt{1-\nu^2}/(1+\nu)\le 1/(1+\nu)$, the difference of the square roots in Eq.~\eqref{firstblock} is at least $\sqrt{P_L}\,\nu/2$. Thus $\Ts-S_L^*\ge(\Ts-2)P_L\nu^2/8$.

\subsection{Size and spacing of the leading weights at criticality}
At $h=1$, Eq.~\eqref{symbol} gives $f_1(k)=-ie^{ik/2}$ for $0<k<2\pi$, hence $[Q_L(1)]_{ij}=1/[\pi(1/2-i+j)]$. Both the size of $P_L$ and the smallest singular value $\nu$ can be read from a single auxiliary matrix. Let $C$ be the fermion correlation matrix of $2L$ sites of the half-filled XX chain. The occupied momenta $[-\pi/2,\pi/2]$ give
\begin{equation}
 C_{mn}=\frac{\sin[\pi(m-n)/2]}{\pi(m-n)}\quad(m\ne n),
 \qquad C_{mm}=\tfrac12 .
\end{equation}
Order the odd sites first and the even sites second in $2C-I$. Its diagonal blocks vanish. In the upper right block, $m=2i-1$ and $n=2j$ give $(-1)^{i-j}[Q_L(1)]_{ij}$. Conjugating by alternating diagonal signs removes $(-1)^{i-j}$. The resulting matrix has off-diagonal blocks $Q_L(1)$ and $Q_L(1)^{\mathsf T}$, so its eigenvalues are $\pm\nu_j(1)$. The two eigenvalues of $C$ nearest $1/2$ are $(1\pm\nu(1))/2$. They are distinct because $Q_L(1)$ is a Cauchy matrix with distinct row and column parameters and no zero denominators, hence is invertible.

Theorem~1.3 of Deift, Its, and Krasovsky~\cite{dik} bounds the separation of consecutive eigenvalues in the interior of the gap of a two-valued Toeplitz symbol from below by a positive constant divided by $\log(2L)$. Here the symbol of $C$ is the indicator of an arc of length $\pi$. This arc occupies one half of the circle and thus satisfies the rational-arc hypothesis. Rotating the arc conjugates $C$ by a diagonal unitary. Remark~1.5 permits an affine rescaling of the two symbol values. For large $L$ the theorem places eigenvalues in fixed intervals on both sides of $1/2$, inside the gap $(0,1)$. The two central eigenvalues therefore lie in a fixed compact subinterval of the gap, where the spacing estimate applies. Their separation is $\nu(1)$.

For an eigenvalue $\lambda$ of $C$, the two occupation probabilities of the corresponding XX mode are $\lambda$ and $1-\lambda$~\cite{cov}. The central symmetry pairs every $\lambda=(1+\nu_j)/2$ with $1-\lambda$, so both modes in this pair contribute $(1+\nu_j)/2$ to the product of maximal probabilities. Thus the largest XX weight on $2L$ sites equals $P_L(1)^2$. Equation~(17) of Or\'us \emph{et al.}~\cite{orus}, for one occupied momentum interval, gives the negative logarithm of this weight as $\frac16\log(2L)+O(1)$. Consequently there are positive constants $k_1,k_2$ independent of $L$ such that
\begin{equation}
 P_L(1)\ge k_1 L^{-1/12},\qquad
 \nu(1)\ge \frac{k_2}{\log(2L)} .
 \label{critblock}
\end{equation}
The constants can be reduced to cover the finitely many smaller $L$, since both quantities are positive there.

\subsection{How far the critical estimates persist}
Put $\eta=h-1$ and $q=\min(k,2\pi-k)$.  For nonzero complex $u,v$ one has $\bigl|u/|u|-v/|v|\bigr|\le2|u-v|/|v|$. With $u=h-e^{ik}$, $v=1-e^{ik}$, and $|1-e^{ik}|\ge2q/\pi$, this gives $|f_h-f_1|\le\min(2,\pi\eta/q)$. Integrating over momentum gives, uniformly in $r$,
\begin{equation}
\begin{aligned}
 |g_r(h)-g_r(1)|&\le\frac1\pi\int_0^\pi\min(2,\pi\eta/q)\,dq\\
 & =\eta[1+\log(2/\eta)]\qquad(0<\eta\le1).
\end{aligned}
\end{equation}
Write $\delta_L=\|Q_L(h)-Q_L(1)\|$. An $L$-by-$L$ matrix has norm at most $L$ times its largest absolute entry. Since $\eta=e^{1/x}-1$, the entry estimate gives $\delta_L\le K L\log x/x$ near criticality for a fixed $K$. Each singular value moves by at most $\delta_L$. Also $|\log(1+u)-\log(1+v)|\le|u-v|$ for $u,v\ge0$, so Eq.~\eqref{leadingblock} gives $|\log P_L(h)-\log P_L(1)|\le L\delta_L$. Uniformly for $1\le L\le\sqrt{x}/\log x$, one has $\delta_L=O(x^{-1/2})$ and $L\delta_L=O(1/\log x)$. The former is smaller than half the lower bound on $\nu(1)$ for large $x$, and the latter changes $P_L$ by at most a bounded factor. Equations~\eqref{firstblock}, \eqref{leadingblock}, and \eqref{critblock} now give, with a field-independent constant $k_3>0$,
\begin{equation}
 \Ts-S_L^*(x)\ge k_3\,\frac{L^{-1/12}}{[\log(2L)]^2},
 \qquad 1\le L\le\frac{\sqrt{x}}{\log x}.
 \label{quantlower}
\end{equation}

Suppose a sequence of block measurements resolves either half-chain target. Write $d$ for its deficit ($\ds$ or $d_{\rm opt}$). The achieved expectation then satisfies $\Ts-S=d+o(d)$. Since $S\le S_L^*$ and $d\le\ds$, Eq.~\eqref{deficit} gives $\Ts-S_L^*\le(1+o(1))d=O(x^{-1/24}/\log x)$. Within the range of Eq.~\eqref{quantlower}, $\log(2L)\le\log x$ for large $x$. The two estimates require $L^{1/12}\ge k_4 x^{1/24}/\log x$ for some $k_4>0$. Raising both sides to the twelfth power gives $L\ge k_4^{12}\sqrt{x}/(\log x)^{12}$. Larger $L$ already exceed $\sqrt{x}/\log x$. Thus the lower length bound holds for relative resolution of either target, including the prescribed tolerance $x^{-b}$ of Eq.~\eqref{window}.

\section{What finite blocks can resolve}\label{sec:resolve}
\subsection{Two neighboring spins}
\label{sec:two-spins}
For one spin per party, the critical correlation matrix with entries $\langle\sigma_0^u\sigma_1^v\rangle$, $u,v=X,Y,Z$, is diagonal by spin parity and reality of the ground state. The diagonal entries $-g_1,-g_{-1},g_0^2-g_1g_{-1}$ equal $2/\pi,-2/(3\pi),16/(3\pi^2)$, respectively. Call this matrix $T$. For nonconstant projective settings, write the sum and difference of Bob's unit Bloch directions as $2\cos\theta\,e$ and $2\sin\theta\,f$ with orthonormal $e,f$. Optimizing Alice's two unit directions and using Cauchy--Schwarz bounds $|S|$ by
\begin{equation}
 2\sqrt{\|Te\|^2+\|Tf\|^2}\le 2\sqrt{\Tr(T^{\mathsf T}T)} .
\end{equation}
The trace is $40/(9\pi^2)+256/(9\pi^4)<1$ since $\pi>3$. For projective settings each observable squares to the identity. Squaring the CHSH operator $\mathcal B$ in Eq.~\eqref{bell} then gives
\begin{equation}
 \mathcal B^2=4I-[A_0,A_1]\otimes[B_0,B_1].
\end{equation}
A constant setting makes one commutator vanish, so $\mathcal B^2=4I$ and $|S|\le2$. Constant outputs attain $2$. The same bound holds for the two-outcome POVMs of Sec.~\ref{sec:setup}. In the eigenbasis of each self-adjoint contraction, replace an eigenvalue $a$ by a sign that equals $+1$ with probability $(1+a)/2$ and $-1$ otherwise. The resulting projective observable averages to the original contraction. Make independent choices for the four settings. By multilinearity their CHSH expectation averages to the original $S$, and every projective choice obeys $|S|\le2$. The reflection proof in the endnote~\cite{note:reflection} gives $S_1^*=2$ for every $h>1$ as well, since uniqueness makes the ground state invariant under reflection about site 0. This agrees with the monogamy constraint on pairwise tests in an infinite translation-invariant spin chain~\cite{oliveira}.

\subsection{Approaching Tsirelson's bound with growing blocks}
\label{sec:fixed-accuracy}
If the block length $L(x)$ tends to infinity as $x\to\infty$, then the best block expectation $S_{L(x)}^*(x)$ tends to $\Ts$, however slowly $L(x)$ grows. To see why, fix $\epsilon>0$. The critical half-chain supremum derived in the Introduction from Ref.~\cite{keyl} supplies settings with expectation above $\Ts-\epsilon/3$. Approximate each setting by finite-support self-adjoint contractions on its own half using bounded strong density. Products of these uniformly bounded approximants converge strongly, so some finite tuple has expectation above $\Ts-2\epsilon/3$. Keep these settings fixed while varying the field strength $h$. Their expectations are continuous at $h=1$ because even Pauli-string expectations are finite sums of products of Fourier coefficients of $f_h$ by Wick's rule, and the coefficients converge by dominated convergence. Strings with an odd number of $X$ or $Y$ factors have zero expectation by spin parity. Eventually the blocks contain these supports, so the same four settings attain $S>\Ts-\epsilon$. Because the proof fixes $\epsilon$ before taking $h\to1^+$, it establishes convergence without a rate.

Consider blocks of $L=\lfloor x^\beta\rfloor$ spins per observer, where $0<\beta<1/2$ is fixed and $\lfloor x^\beta\rfloor$ denotes the integer part of $x^\beta$. Their best expectation tends to $\Ts$ by the preceding argument. To compare their deficit with the half-chain deficit, observe that these blocks eventually lie in the range of Eq.~\eqref{quantlower}. Dividing that bound by the upper estimate in Eq.~\eqref{deficit} gives, for a constant $k_\beta>0$,
\begin{equation}
 \frac{\Ts-S_L^*}{\ds}
 \ge k_\beta\,\frac{x^{(1-2\beta)/24}}{\log x}
 \longrightarrow\infty .
\end{equation}
The ratio is at least as large with $d_{\rm opt}$ in the denominator. The block and half-chain optima approach $2\sqrt2$, but the block expectation approaches it more slowly. For these block lengths, the discrepancy due to finite access eventually exceeds any fixed multiple of the half-chain correction.

\section{Discussion}\label{sec:discussion}
The square root in the necessary length bound has a spectral origin. A finite interval has two endpoints and a largest critical weight of order $L^{-1/12}$, whereas the disordered half-chain has a single cut and a largest weight of order $x^{-1/24}$. Equating these two powers gives the scale $\sqrt{x}$ in the lower bound. A matching upper bound at that scale is still unknown.

To see how much Alice's limited reach matters, suppose that she controls $L$ spins and Bob can measure all spins outside her block. Even with this freedom on Bob's side, the two largest eigenvalues of Alice's reduced density matrix impose a minimum distance between their best CHSH expectation and $2\sqrt2$. For the block lengths $L=\lfloor x^\beta\rfloor$ with fixed $0<\beta<1/2$, their best CHSH expectation eventually misses the half-chain value by more than the entire correction they are trying to resolve. Alice must therefore control more spins. The sufficient bound, in turn, controls the recovery of every half-chain setting. Both estimates therefore leave room for a sharper length criterion.

For any pure state with a Schmidt decomposition across the cut, Eq.~\eqref{specbound} bounds the sorted-pairing deficit by $(\Ts-2)p_1$. Hence, whenever the half-chain min-entropy satisfies $-\log p_1=(\mathsf c/12)\log x+O(1)$, the deficit obeys $\ds=O(x^{-\mathsf c/12})$. A lower bound with the same power requires information about how the Schmidt weights are paired. In the disordered Ising chain, the first pair contributes an amount of order $p_1/(\log x)^2$. Since all pair deficits are nonnegative, this contribution and the upper bound already fix the power $x^{-1/24}$ of the total deficit. The multiplicities of the higher entanglement levels determine which additional pairs have unequal weights. Counting these pairs strengthens the lower bound to order $p_1/(\log x)^{3/2}$ [Eq.~\eqref{deficit}]. It remains open which other near-critical chains have a sorted-pairing deficit with the same leading power as their largest Schmidt weight.

At the critical field strength $h=1$, the half-chain algebras in the ground-state
representation cease to be of type~I and satisfy Haag duality.
Together these properties give the half-chain CHSH supremum
$\Ts$~\cite{keyl}. Our results establish two levels of access to
the near-critical Bell correlations. As the field strength approaches
its critical value from above, the best block expectation tends to
Tsirelson's bound for any $L(x)\to\infty$, however slowly the blocks
grow (Sec.~\ref{sec:fixed-accuracy}). For any fixed $b>1/24$, observers controlling $\lceil C_b x\log x\rceil$ spins each can also
choose measurements whose shortfall from the bound agrees with the
half-chain reference deficit to leading order, $(\Ts-S)/\ds\to1$. Targeting the half-chain supremum gives the corresponding statement with $d_{\rm opt}$.
Consider instead $L=\lceil\sqrt{x}\rceil$ spins per observer. As criticality is approached, each block contains increasingly many spins, yet occupies a fraction $La/\xi=L/x\sim 1/\sqrt{x}$ of one correlation length. For these blocks it remains open whether settings can achieve $|S-\Ss|/\ds\to0$, and whether they can approximate the half-chain supremum to within $o(d_{\rm opt})$.

\begin{acknowledgments}
The author thanks his longtime collaborators Marcelo Guimarães and Silvio Sorella for the many discussions of Bell correlations that motivated this work. He is especially grateful to Marcelo Guimarães for showing that optimization over all half-chain measurements preserves the exponent of the half-chain deficit and for deriving a stronger lower bound on the required block length from the two largest eigenvalues of a block's reduced density matrix.

The author acknowledges partial financial support from CNPq under Grant No.~319060/2025-0.
\end{acknowledgments}

\section*{Data Availability}
The results are derived analytically from the Hamiltonian specified in the text. No external dataset is required to reproduce them.

\section*{AI Use Disclosure}
The author used OpenAI Codex (ChatGPT, model GPT~6.2 Astra) and Claude (Anthropic, model Fable~5.2) for exploratory calculations, analytical derivations, cross-checks, and assistance in revising the manuscript. The author directed the work, verified all calculations and derivations, and takes sole responsibility for the scientific content, including its interpretation and conclusions.

\appendix
\section{Evaluating the two normalization products}\label{app:products}
The normalization product at $t=1$ is $P(z)=\prod_{n\ge1}(1+z^{2n-1})$, where $z=e^{-s}$. Replacing $z$ by $z^t$ gives $Z(t)=P(z^t)$. In the Ising spectrum, $z$ is the ratio of configuration probabilities at consecutive occupied levels separated by $s$. In the theta functions below it plays the role of the \emph{elliptic nome}.

Denote Jacobi's theta functions at zero argument by $\vartheta_j=\vartheta_j(0,z)$. Define $U=\prod_{n\ge1}(1+z^{2n})$ and $V=\prod_{n\ge1}(1-z^{2n-1})$. The Jacobi products and modulus identities~\cite{ww,dlmf} give
\begin{equation}
 \frac{\vartheta_2}{\vartheta_3}
 =2z^{1/4}\frac{U^2}{P(z)^2}=\sqrt k,\qquad
 \frac{\vartheta_4}{\vartheta_3}
 =\frac{V^2}{P(z)^2}=\sqrt{k'}.
\end{equation}
Multiplying the products gives $U V P(z)=1$, since $U=\prod(1-z^{4n})/(1-z^{2n})$ and $VP(z)=\prod(1-z^{4n-2})$. Thus $kk'=4z^{1/2}/P(z)^{12}$, proving Eq.~\eqref{p1closed} by $p_1=1/P(z)$, in agreement with Eq.~(15) of Ref.~\cite{peschelzhao}.

For $z^{1/2}$ the moduli are $k_1=2\sqrt{k}/(1+k)$ and $k_1'=(1-k)/(1+k)$ (Landen's transformation~\cite{ww}). Evaluating $P$ at $z^{1/2}$ and $z$ with their respective moduli, we obtain
\begin{equation}
 M=\frac{P(z^{1/2})}{\sqrt{P(z)}}
   =2^{1/12}\frac{(kk')^{1/24}}{(k_1k_1')^{1/12}} .
\end{equation}
With $k'^2=(1-k)(1+k)$, this ratio simplifies to Eq.~\eqref{Mclosed}.

For the subleading correction to the spacing, put $y=k'^2=1-e^{-2/x}$ and $z'=\exp[-\pi K(k)/K(k')]$. The small-$y$ expansion is $z'=(y/16)[1+y/2+21y^2/64+O(y^3)]$~\cite{dlmf}. Substituting $y=2/x-2/x^2+4/(3x^3)+O(x^{-4})$ gives $z'=(8x)^{-1}[1-1/(48x^2)+O(x^{-3})]$. Therefore $\pi^2/s=-\log z'=\log(8x)+1/(48x^2)+O(x^{-3})$. Only the leading behavior enters the block estimates.

\section{Clustering for two separated half-lines}\label{app:cluster}

Consider first contractions $O_E$ and $O_B$ supported on finite subsets of $E$ and $B$. We seek a bound on their connected correlation that remains valid as those subsets exhaust the half-lines. Write $O_B(t)$ for the time evolution of $O_B$ and $F(t)=\omega([O_E,O_B(t)])$. Choose a fixed $\mu>0$. Theorem~2.1 of Ref.~\cite{lr}, with distance weight $e^{-\mu r}/(1+r)^2$, implies
\begin{equation}
 |F(t)|\le \|[O_E,O_B(t)]\|
 \le c_\mu(e^{v|t|}-1)
 \sum_{i\in E,\,j\in B} e^{-\mu|i-j|}.
\end{equation}
Here we have bounded the two finite support sums by the sums over their half-lines and dropped $(1+r)^{-2}\le1$. The constants $c_\mu$ and $v$ can be fixed for all $h$ near the critical field strength because the interaction has finite range and uniformly bounded strength. The nearest sites are separated by $L+1$ lattice spacings. Summing from these sites outwards gives
\begin{equation}
 \sum_{u,w\ge0}e^{-\mu(L+1+u+w)}
 =\frac{e^{-\mu(L+1)}}{(1-e^{-\mu})^2}.
\end{equation}
In particular $|F(t)|\le K_\mu e^{-\mu L}(e^{v|t|}-1)$ for a constant $K_\mu$ independent of the sizes of the supports.

To extract the equal-time correlation from $F$, set $U=O_E-\omega(O_E)I$ and $V_B=O_B-\omega(O_B)I$. Subtracting these scalars preserves the commutator. Since the operators commute at equal time, both orderings have the same expectation $\chi=\omega(UV_B)=\omega(V_BU)$. Let $P(d\mathcal E)$ be the spectral measure of the Hamiltonian generating time evolution in the ground-state representation, with ground energy zero. Inserting it between the two operators gives
\begin{equation}
\begin{aligned}
 d\eta_+(\mathcal E)&=\langle\Omega|U P(d\mathcal E)V_B|\Omega\rangle,\\
 d\eta_-(\mathcal E)&=\langle\Omega|V_B P(d\mathcal E)U|\Omega\rangle,\\
 F(t)&=\int_g^\infty e^{it\mathcal E}\,d\eta_+(\mathcal E)
       -\int_g^\infty e^{-it\mathcal E}\,d\eta_-(\mathcal E).
\end{aligned}
\end{equation}
Centering removes the projection onto the unique ground vector, so both measures are supported on excitation energies $\mathcal E\ge g$. Each has total mass $\chi$. Their total variations are at most one. For instance, Cauchy--Schwarz applied to the mutually orthogonal spectral projections bounds the variation of $\eta_+$ by $\|U^\dagger\Omega\|\,\|V_B\Omega\|$. Each centered vector has squared norm equal to a variance bounded by the squared norm of the original contraction. The reversed ordering obeys the same bound.

Following the Gaussian filter argument of Ref.~\cite{ns}, weight the commutator by a Gaussian of width parameter $\alpha>0$ and form
\begin{equation}
 I_\alpha=\frac{1}{2\pi i}\int_{\mathbb R}e^{-\alpha t^2}F(t)\frac{dt}{t}.
\end{equation}
The commutator estimate gives $F(t)=O(|t|)$ near zero. For a single frequency $\nu$, the corresponding integral is taken in the symmetric principal-value sense. Adding $1/2$ defines its multiplier,
\begin{equation}
\begin{aligned}
 m_\alpha(\nu)
 &=\frac12+\frac{1}{2\pi i}\operatorname{PV}
       \int_{\mathbb R}e^{-\alpha t^2}e^{it\nu}\frac{dt}{t}\\
 &=\frac12+\int_0^\nu
       \frac{e^{-u^2/(4\alpha)}}{2\sqrt{\pi\alpha}}\,du .
\end{aligned}
\end{equation}
The second line follows by differentiating in $\nu$, taking the Fourier transform of the Gaussian, and using $m_\alpha(0)=1/2$. For the finite-support operators used here one can integrate the spectral representation term by term. Indeed, the commutator of the Hamiltonian with a local operator is a finite sum of bounded terms, so the corresponding local vectors have finite first energy moment. In the symmetric integral only $\sin(t\mathcal E)/t$ survives, and its absolute value is bounded by $\mathcal E$. The two constant halves cancel in $I_\alpha$ because the spectral measures have equal mass. Thus the difference between the desired correlation and the filtered integral is
\begin{equation}
 \chi-I_\alpha
 =\int_g^\infty [1-m_\alpha(\mathcal E)]\,d\eta_+
  +\int_g^\infty m_\alpha(-\mathcal E)\,d\eta_- .
\end{equation}
For $\mathcal E\ge g$ both multipliers coincide. In the Gaussian tail integral write $u=\mathcal E+y$, $y\ge0$, and use $u^2\ge\mathcal E^2+y^2$. The common tail therefore satisfies $1-m_\alpha(\mathcal E)=m_\alpha(-\mathcal E)\le e^{-g^2/(4\alpha)}/2$. Applying the variation bound to each spectral integral, we obtain $|\chi-I_\alpha|\le e^{-g^2/(4\alpha)}$.

Split $I_\alpha$ into the integrals $I_<$ and $I_>$ over $|t|\le t_0$ and $|t|>t_0$, respectively. In the first integral use $(e^{vt}-1)/t\le ve^{vt}$ for $t>0$ and the half-line commutator estimate. In the second, $|F(t)|\le2$ follows from the original two contractions, and $1/t\le t/t_0^2$ for $t\ge t_0$. Integrating over both signs of $t$ yields
\begin{equation}
\begin{aligned}
 |I_<|&\le\frac{K_\mu}{\pi}e^{-\mu L}\int_0^{t_0}ve^{vt}\,dt
       \le\frac{K_\mu}{\pi} e^{-\mu L+vt_0},\\
 |I_>|&\le\frac{2}{\pi t_0^2}\int_{t_0}^\infty t e^{-\alpha t^2}\,dt
       =\frac{e^{-\alpha t_0^2}}{\pi\alpha t_0^2}.
\end{aligned}
\end{equation}
Take $t_0=\mu L/(2v)$ so the first term decays as $e^{-\mu L/2}$. Choose $\alpha=g/(2t_0)$ so the long-time term and the frequency tail have the same exponent,
\begin{equation}
 \alpha t_0^2=\frac{g^2}{4\alpha}=\frac{g\mu L}{4v}.
\end{equation}
For $\ell=\max\{2/\mu,4v/(\mu g)\}$ and $L\ge\ell$, both exponents $\mu L/2$ and $\alpha t_0^2$ are at least $L/\ell\ge1$. Adding the three estimates bounds $|\chi|$ by $C_0e^{-L/\ell}$ uniformly near criticality.

Finite-support contractions on each half-line approximate every contraction in its von Neumann algebra in the strong operator topology, by Kaplansky density and norm approximation by local spin operators. Products of these uniformly bounded approximants also converge strongly, so their connected correlations converge in the ground vector. The same estimate holds for $A,F$ by reflection. Taking the two suprema gives Eq.~\eqref{cluster}.


\begin{thebibliography}{34}
\makeatletter\let\auto@bib@innerbib\@empty\makeatother
\bibitem{pfeuty} P. Pfeuty, The one-dimensional Ising model with a transverse field, \journalref{10.1016/0003-4916(70)90270-8}{Ann. Phys. (N.Y.) \textbf{57}, 79 (1970)}.
\bibitem{keyl} M. Keyl, T. Matsui, D. Schlingemann, and R. F. Werner, Entanglement, Haag-duality, and type properties of infinite quantum spin chains, \journalref{10.1142/S0129055X0600284X}{Rev. Math. Phys. \textbf{18}, 935 (2006)}, \href{https://arxiv.org/abs/math-ph/0604071}{arXiv:math-ph/0604071} (numbering used here).
\bibitem{chsh} J. F. Clauser, M. A. Horne, A. Shimony, and R. A. Holt, Proposed experiment to test local hidden-variable theories, \journalref{10.1103/PhysRevLett.23.880}{Phys. Rev. Lett. \textbf{23}, 880 (1969)}.
\bibitem{tsir} B. S. Cirel'son, Quantum generalizations of Bell's inequality, \journalref{10.1007/BF00417500}{Lett. Math. Phys. \textbf{4}, 93 (1980)}.
\bibitem{note:keyl}{The result for the full Ising half-chains follows from two theorems of Keyl \emph{et al.}~\cite{keyl}. Setting the anisotropy $\gamma=1$ and the field parameter $\lambda=1$ in their infinite-chain XY Hamiltonian, Eq.~(11), removes the $YY$ interaction and gives twice our Hamiltonian at $h=1$, with the same ground state. Their Theorem~6.1 establishes Haag duality in the Hilbert-space representation of this state. This means that each half-chain algebra consists of precisely the bounded operators that commute with every observable on the opposite half. It also establishes that neither algebra is of type~I. Purity makes the half-chain pair a simple bipartite system in their terminology. Under Haag duality, the implication $(3)\Rightarrow(5)$ in their Theorem~4.9 then gives maximal Bell violation for every normal state in this representation, including the ground state itself, which is represented by a unit vector. Their Definition~3.6, Eq.~(16), includes a factor of $1/2$ in the Bell correlation. Their value $\sqrt2$ therefore means that, for every $\epsilon>0$, half-chain measurements exist with CHSH expectation greater than $2\sqrt2-\epsilon$ in our convention.}
\bibitem{note:reflection}{Reflection about Alice's site $0$ leaves the ground state invariant. Bob's second setting can therefore be measured on site $-1$ with the same correlations with either of Alice's settings. It can now be measured jointly with his first setting on site $1$. For each pair of outcomes $b,b'\in\{-1,1\}$, one of the CHSH coefficients $b+b'$ and $b-b'$ vanishes and the other equals $\pm2$. Alice's conditional mean lies in $[-1,1]$, so taking the average gives $|S|\leq2$, where $S$ is the CHSH expectation. Section~\ref{sec:two-spins} verifies the bound using the exact spin correlations.}
\bibitem{batle} J. Batle and M. Casas, Nonlocality and entanglement in the $XY$ model, \journalref{10.1103/PhysRevA.82.062101}{Phys. Rev. A \textbf{82}, 062101 (2010)}.
\bibitem{justino} L. Justino and T. R. de Oliveira, Bell inequalities and entanglement at quantum phase transitions in the $XXZ$ model, \journalref{10.1103/PhysRevA.85.052128}{Phys. Rev. A \textbf{85}, 052128 (2012)}.
\bibitem{oliveira} T. R. de Oliveira, A. Saguia, and M. S. Sarandy, Nonviolation of Bell's inequality in translation invariant systems, \journalref{10.1209/0295-5075/100/60004}{EPL \textbf{100}, 60004 (2012)}. See Theorem~1 and the appended erratum in \href{https://arxiv.org/abs/1208.5503v3}{arXiv:1208.5503v3}.
\bibitem{matsui} T. Matsui, Boundedness of entanglement entropy and split property of quantum spin chains, \journalref{10.1142/S0129055X13500177}{Rev. Math. Phys. \textbf{25}, 1350017 (2013)}. See Corollary~1.6 and the discussion following Eq.~(2.2) in \href{https://arxiv.org/abs/1109.5778}{arXiv:1109.5778}.
\bibitem{peschel} I. Peschel, M. Kaulke, and \"O. Legeza, Density-matrix spectra for integrable models, \href{https://arxiv.org/abs/cond-mat/9810174}{Ann. Phys. (Leipzig) \textbf{8}, 153 (1999)}.
\bibitem{liang} Y.-C. Liang and A. C. Doherty, Better Bell-inequality violation by collective measurements, \journalref{10.1103/PhysRevA.73.052116}{Phys. Rev. A \textbf{73}, 052116 (2006)}.
\bibitem{swvac} S. J. Summers and R. Werner, Bell's inequalities and quantum field theory. II. Bell's inequalities are maximally violated in the vacuum, \journalref{10.1063/1.527734}{J. Math. Phys. \textbf{28}, 2448 (1987)}.
\bibitem{swwedge} S. J. Summers and R. Werner, Maximal violation of Bell's inequalities is generic in quantum field theory, \journalref{10.1007/BF01207366}{Commun. Math. Phys. \textbf{110}, 247 (1987)}.
\bibitem{caribewedge} J. G. A. Carib\'e, M. S. Guimar\~aes, I. Roditi, and S. P. Sorella, Modular theory and the Bell-CHSH inequality in relativistic scalar quantum field theory, \journalref{10.1140/epjc/s10052-026-16066-4}{Eur. Phys. J. C \textbf{86}, 823 (2026)}.
\bibitem{majoranawedge} M. S. Guimar\~aes, I. Roditi, and S. P. Sorella, Majorana bilinears, compact modular seeds, and the approach to the Tsirelson bound, \journalref{10.1103/gqwf-q1qf}{Phys. Rev. D \textbf{114}, 105026 (2026)}.
\bibitem{swtangent} S. J. Summers and R. Werner, Maximal violation of Bell's inequalities for algebras of observables in tangent spacetime regions, \href{https://www.numdam.org/item/AIHPA_1988__49_2_215_0/}{Ann. Inst. H. Poincar\'e Phys. Th\'eor. \textbf{49}, 215 (1988)}.
\bibitem{note:pfeuty}In Pfeuty's notation [Ref.~\cite{pfeuty}, Eq.~(2.1), p.~80], $S^x=X/2$ and $S^z=Z/2$. Matching the coefficients of $-J S_j^x S_{j+1}^x$ and $-\Gamma S_j^z$ to our Hamiltonian gives $J=4$, $\Gamma=2h$, and $\lambda=J/(2\Gamma)=1/h$. His Eqs.~(2.6) and (2.10), p.~81, give $\varepsilon(q)=\Gamma\sqrt{1+\lambda^2+2\lambda\cos q}$ at lattice momentum $q$. The minimum, at $q=\pi$, is $\Gamma(1-\lambda)=2(h-1)$. His Eq.~(3.8) gives the large-distance behavior of $\rho^x(r)=\langle S_0^x S_r^x\rangle=\langle X_0X_r\rangle/4$.
\bibitem{nielsenchuang} M. A. Nielsen and I. L. Chuang, \emph{Quantum Computation and Quantum Information}, 10th anniversary ed. (Cambridge University Press, Cambridge, 2010), Sec.~2.2.6, p.~90.
\bibitem{peschelzhao} I. Peschel and J. Zhao, On single-copy entanglement, \journalref{10.1088/1742-5468/2005/11/P11002}{J. Stat. Mech. (2005) P11002}.
\bibitem{dlmf} \emph{NIST Digital Library of Mathematical Functions}. See
\href{https://dlmf.nist.gov/19.12.E1}{Eq.~19.12.1} (elliptic integral near $k=1$),
\href{https://dlmf.nist.gov/19.5.E5}{Eq.~19.5.5} (series parameter),
\href{https://dlmf.nist.gov/20.5.E2}{Eqs.~20.5.2--20.5.4} (Jacobi products), \href{https://dlmf.nist.gov/22.2.E2}{Eq.~22.2.2} (both elliptic moduli),
\href{https://dlmf.nist.gov/27.14.E3}{Eqs.~27.14.3} and \href{https://dlmf.nist.gov/27.14.E4}{27.14.4} (partition generating function and Euler's pentagonal identity).
\bibitem{eisertcramer} J. Eisert and M. Cramer, Single-copy entanglement in critical quantum spin chains, \journalref{10.1103/PhysRevA.72.042112}{Phys. Rev. A \textbf{72}, 042112 (2005)}.
\bibitem{orus} R. Or\'us, J. I. Latorre, J. Eisert, and M. Cramer, Half the entanglement in critical systems is distillable from a single specimen, \journalref{10.1103/PhysRevA.73.060303}{Phys. Rev. A \textbf{73}, 060303(R) (2006)}.
\bibitem{calabresecardy} P. Calabrese and J. Cardy, Entanglement entropy and conformal field theory, \journalref{10.1088/1751-8113/42/50/504005}{J. Phys. A \textbf{42}, 504005 (2009)}.
\bibitem{bardyn} C.-E. Bardyn, T. C. H. Liew, S. Massar, M. McKague, and V. Scarani, Device-independent state estimation based on Bell's inequalities, \journalref{10.1103/PhysRevA.80.062327}{Phys. Rev. A \textbf{80}, 062327 (2009)}.
\bibitem{kaniewski} J. Kaniewski, Analytic and nearly optimal self-testing bounds for the Clauser-Horne-Shimony-Holt and Mermin inequalities, \journalref{10.1103/PhysRevLett.117.070402}{Phys. Rev. Lett. \textbf{117}, 070402 (2016)}, Proposition~1 and Eq.~(10).
\bibitem{liebrobinson} E. H. Lieb and D. W. Robinson, The finite group velocity of quantum spin systems, \journalref{10.1007/BF01645779}{Commun. Math. Phys. \textbf{28}, 251 (1972)}.
\bibitem{lr} B. Nachtergaele, Y. Ogata, and R. Sims, Propagation of correlations in quantum lattice systems, \journalref{10.1007/s10955-006-9143-6}{J. Stat. Phys. \textbf{124}, 1 (2006)}.
\bibitem{ns} B. Nachtergaele and R. Sims, Lieb-Robinson bounds and the exponential clustering theorem, \journalref{10.1007/s00220-006-1556-1}{Commun. Math. Phys. \textbf{265}, 119 (2006)}.
\bibitem{uhl} A. Uhlmann, The ``transition probability'' in the state space of a $*$-algebra, \journalref{10.1016/0034-4877(76)90060-4}{Rep. Math. Phys. \textbf{9}, 273 (1976)}.
\bibitem{fvdg} C. A. Fuchs and J. van de Graaf, Cryptographic distinguishability measures for quantum-mechanical states, \journalref{10.1109/18.761271}{IEEE Trans. Inf. Theory \textbf{45}, 1216 (1999)}.
\bibitem{cov} I. Peschel, Calculation of reduced density matrices from correlation functions, \journalref{10.1088/0305-4470/36/14/101}{J. Phys. A \textbf{36}, L205 (2003)}.
\bibitem{dik} P. Deift, A. Its, and I. Krasovsky, Eigenvalues of Toeplitz matrices in the bulk of the spectrum, Bull. Inst. Math. Acad. Sin. (N.S.) \textbf{7}, 437 (2012), \href{https://arxiv.org/abs/1110.4089v2}{arXiv:1110.4089v2}, Theorem~1.3 and Remark~1.5.
\bibitem{ww} E. T. Whittaker and G. N. Watson, \emph{A Course of Modern Analysis}, 4th ed. (Cambridge University Press, Cambridge, 1927), Chaps. XXI and XXII.
\end{thebibliography}
\end{document}